\documentclass[12pt]{article}
\usepackage{amsmath}
\usepackage{amsfonts}
\usepackage{epsfig}
\newcommand{\beq}{\begin{equation}}
\newcommand{\eeq}{\end{equation}}

\newcommand{\pd}{\partial}
\newcommand{\edc}{\end{document}}

\newcommand{\bal}{\bar {\alpha}}
\newcommand{\bga}{\bar{\gamma}}

\newcommand{\edo}{\end{document}}
\newcommand{\ep}{\epsilon}
\newcommand{\psid}{\psi^\dagger}
\newcommand{\phid}{\phi^\dagger}

\newcommand{\cl}{{\cal L}}
\newcommand{\sqq}{\sqrt{2}}

\title{\bf Probabilities for cut local pomerons}
\author{M.A.Braun  \\
S.Peterburg State university, Russia}

\begin{document}
\maketitle

\abstract
{The cut pomeron  distribution is studied in the Regge-Gribov pomeron
model in the no-loop approximation. The technique of introducing
separate fields
for cut and uncut pomerons to satisfy the AGK rules,
proposed long ago by
other authors, is used. The relevant equations are solved numerically.
The  found probabilities $P_n$ for $n$ cut pomerons behave as
$C\exp\Big(-\Delta(Y,\lambda)n\Big)$ where $Y$ and $\lambda$ are
the rapidity and coupling constant. The probabilities exist only in
a restricted domain
of $Y$ and $\lambda$ where $\Delta>0$. Outside this domain
probabilistic interpretation is impossible. Convoluting $P_n$
with the Poissonian particle multiplcity from a single pomeron,
probabilities and entropy
for particle production are found. The latter  grows
roughly as $\ln Y$}

\section{Introduction}
A probabilistic picture for scattering can be based on partial
cross-sections $\sigma_n$ for production of $n$ additional observed particles,
so that
\[\sigma^{tot}=\sum_{n=0}\sigma_n\]
with $\sigma_0=\sigma^{el}$. Accordingly one can introduce
multiplicity distribution
\[P^{prod}_n=\frac{\sigma_n}{\sigma^{tot}},\ \ \sum_{n=0}P^{prod}(n)=1\]
which is experimentally observable and so connects to the data.

At high energies the strong interactions can be described by  exchanges
of BFKL pomerons coupled to  participants and interacting between
themselves. As shown in the seminal paper of V.Abramovsky, V.Grbov and
O Kancheli (AGK)   exchanged pomerons can be separated in cut and uncut
\cite{agk}.
 Cut pomerons are responsible for particle production and  uncut ones for
virtual corrections. Production probability of particles from pomerons can be presented
as a convolution
\beq
P^{prod}=P^{pom}\otimes P\label{conv}\eeq
where  $P^{pom}$ is the probability for particle production from a
single cut pomeron and $P$ is the cut pomeron distribution.
Independent production along the BFKL chain standardly leads
$P^{pom}$
to be Poissonian. So the problem to solve is reduced to the cut pomeron
probabilities $P_n$.

In the QCD approach the formal expression for $P_n$ was first
written by A.H Mueller and G,Salam on the basis of the AGK rules for  so called "big loops"
configuration for the amplitude in which it is made of two fan diagrams, stretching from the projectile
and target and joined in the middle ~\cite{ahms}.
Later A. Kormilitzin, E. Levin and A Prygarin also on the basis of the AGK rules
 derived an evolution equation in rapidity for $P_n$
in the fan configuration for the amplitude in the dipole approach
~\cite{alp}.
In this very complicated equation $\pd_yP_n$ for a given number $n$
of dipoles
was related to a sequence of probabilities $P_m$
for all $m\leq n$. Quite recently this equation was
rederived without application of the AGK rules ~\cite{cgl}.
In ~\cite{cgl,levin1} the authors attempted to solve this
equation under different serious approximations and in a certain limiting
domain.

Motivated by complexity, restricted scope and difficulty of solution (even numerical)
in the QCD approach to
cut pomeron distribution we consider in this note a much simpler
model based on local pomerons, which appear as poles  in the
complex angular momentum frame, known as the Regge-Gribov model (RGM).
In RGM we can study not only the fan configuration relevant for hA
scattering but also nucleus-nucleus scattering involving much more complicated
configurations. We neglect pomeron loops which give subdominant contribution
at large atomic numbers and not so large rapidities.
Having in mind small nuclear momenta we put all transferred momenta to zero,
which implies that the impact parameter is conserved and shows itself only
in the external coupling. To separate cut pomerons we apply the
formalism developed in ~\cite{cm1,cm2} in which separate fields are
introduced for pomerons cut  and uncut plus and minus, lying on different
sides of the cut,

Our main result is that the probabilistic interpretation can only be
introduced in a restricted domain of rapidity $Y$ and coupling constant
$\lambda$ for triple pomeron vertex $\lambda\leq \lambda_c(Y)$ where
$\lambda_c$ goes down with $Y$. For fan configurations at $Y=30$
crudely $\lambda_c=0.3$. For general configuration however $\lambda_c$ is
much lower. At $Y=30$ $\lambda_c=0.005$.

Note that complexity of the QCD approach lead to appearance of different
so-called
Toy models with no transverse dimension, ($D_\perp=0$), and so fields depending only on
rapidity. The first such model was introduces long ago in
~\cite{ahm,salam}
in the dipole picture.
It was based on the simplified RGM with only splitting triple pomeron
vertex and $\lambda$ adjusted to virtual corrections in the basic
QCD formula. The probability to find $n$  dipoles ("quanta") was obtained as
\[P^{toy}_n=C\Big(1-e^{-\lambda Y}\Big)^n\]
No distinction  between  cut and uncut quanta was made.

Much later this distinction was made in ~\cite{levpry}.
The authors worked in the pure probabilistic approach.
In the fan configuration
they considered transitions of a cut pomeron in two cut or uncut
pomerons with certain probabilities and on this basis constructed
a  Markov chain for their evolution in rapidity, later generalized
to describe loops.
However, as demonstrated in ~\cite{bondar} the probabilistic picture
can be related to the field-theoretical one only very indirectly,
via probability momenta, and only in absence of pomeron fusion.
So the cut and uncut pomerons in ~\cite{levpry} do not correspond
to similar quantities in RGM and rather pertain to probabilistic
models.

For big loops configuration invariance under the change of the
momentum at which the two fans join was studied in ~\cite{join} and certain
correction to evolution equation were introduced to achieve this
invariance. On this basis
in ~\cite{kll1,kll2,kll3} for $D_\perp=0$  the so called
unitary toy model was proposed , which satisfied their
unitary condition. In the framework of this model
the $S$-matrix was represented by a divergent series of pomeron
exchanges. After the Borel summation and application of the AGK
rules in ~\cite{levin2} the cut pomeron distribution was obtained.
Still later in ~\cite{roa} for the big loops configuration
ambiguities related to the summation of divergent series were
discussed together with some alternatives.
However, as we stressed before the relation of these purely
probabilistic models to  RGM are not direct and remain obscure
for the newly  improved models. Therefore  comparison of their
cut pomeron distribution to ours is hardly possible.

In the end we have to stress that as QCD calculations show the
convolution formula (\ref{conv}) is not strictly correct. The study of single
inclusive cross-section reveals that apart from the contribution from the
pomeron itself there appears an additional term which can be interpreted
as emission from the triple pomeron vertex. It goes without saying that
in RGM, having a phenomenological feature, such emission from the vertex can
be added without problem. Since  nothing is known about such contributions
in multiple inclusive cross-section, we cannot seriously study them
at present, relaying this point to the future. So we shall restrict ourselves
to convolution (\ref{conv}).

\section{Standard RGM}
To introduce our framework and set notations in this section we recall
the well-known facts about the  standard Regge-Grbov model.
It describes the dynamics of pomeron fields $\psi(y,{\bf b})$ and
$\psid(y,\bf b)$ which depend on rapidity $y$ and impact parameter
${\bf b}$
and interact with the participants and themselves with a pure imaginary triple vertex
corresponding to pomeron splitting and fusing. From  the start we make
approximation to neglect loops in  relevant Feynman diagrams. As a result
the model is essentially considered in the  quasi-classical approach.
In application to scattering on nuclei  transferred momenta are
negligible so that the impact parameter is conserved and serves as an external  parameter.
Thus the model essentially transforms into a one-dimensional model in which
suppressing the fixed ${\bf b}$ the fields become functions of only rapidity
$\phi(y)$ and $\phid (y)$. To make the Lagrangian real one
standardly transforms $\psi\to i \psi$ and $\psid\to i\psid$.
Following ~\cite{acj} one further denotes $p=\psi$ and $q=\psid$ to have the
Lagrangian
\beq {\cal L}=p\bar{K}q-
\lambda pq(p+q)+qG_1+pG_2\label{lagr}\eeq
where
$\bar{K}=\overleftrightarrow{\pd}_y/2+\mu$.
and
\[G_1=g({\bf b})\delta(y),\ \ G_2=f({\bf  B-b})\delta(Y-y).\]
One can also introduce
$\bar{K}_\pm=\pm\pd_y+\mu$,
so that  the kinetic term can be also written as
\[{\cal L}_0= p\bar{K}q=p\bar{K}_+q=q\bar{K}_-p.\]

Variaton over $p$ and $q$  gives classical equations of motion
\beq\bar{K}_+q=\lambda(q^2+2pq)-G_2,\ \
\bar{K}_-p=\lambda(p^2+2pg)-G_1.\label{eqmo}\eeq
On these equations we have
\[{\cal L}^{eqm}=p\Big(\lambda(q^2+2pq)-G_2\Big)
-\lambda pq(p+q)+qG_1+pG_2=\lambda p^2q+qG_1,\]
or alternatively
\[{\cal L}^{eqm}=q\Big(\lambda(p^2+2pq)-G_1\Big)
-\lambda pq(p+q)+qG_1+pG_2=\lambda q^2p+pG_2.\]
Thus we get two equivalent expressions for the action
\beq
A=gq(0)+\lambda\int_0^Ydy p^2q=fp(Y)+\lambda\int_0^Ydy q^2p.
\label{act}\eeq

The equations of motion mean
\beq\dot{q}=-\mu q+\lambda(q^2+2pq)-G_2,\ \
\dot{p}=\mu p-\lambda(p^2+2pq)+G_1).\label{eqmorg}\eeq
From these equations it follows that $g$ has a jump $-f$
at $y=Y$ and $p$ has a jump $+g$ at $y=0$ implying
\[p(0)=g,\ \ q(Y)=f.\]

For future  derivation we compare
this formalism with the one introduced in ~\cite{cm1,cm2} for the model
CRGM
with cut and uncut pomerons. The model starts from the Lagrangian
\[{\cal L}_{CRGM}=\psid K\psi
+\lambda\psid(\psid+\psi)\psi+J^\dagger\psi+J\psid.\]
where $K=\bar{K}(\mu\to -\mu)$, so that
$K_+=-\bar{K}_-$ and $K_-=-\bar{K}_+$.
It follows that
\[{\cal L}_{CRGM}=-{\cal L}\Big(p\to\psi,q\to \psid, J_1\to -J,
J_2\to -J^\dagger\Big).\]
Note the overall  "-" sign, so that action for CRGM has to be taken
with the minus sign.

\section{Cut Regge-Gribov model (CRGM)}
In ~\cite{cm1,cm2}  a version of RGM was proposed in which
pomerons are separated in cut and uncut corresponding to real
production of particles and virtual corrections with the AGK rules
fulfilled.

In this model  six fields $\psi_i$
and $\psid_i$
with $i=+,-,c$ are introduced. Cut pomerons are described by $i=c$.
To correspond to  results at $\lambda=0$ and also to ~\cite{bravac}
the Lagrangian is taken here with the opposite signs of $\ep$ and $J$.
\beq
{\cal L}={\cal L}_0+{\cal L}_I+{\cal L}_e\label{lc}\eeq
where subindexes $0,I,e$ denote kinetic, interaction and external parts
respectively:
\beq
{\cal L}_0=\sum_i\ep_i\psid_iK\psi_i.\label{l0}\eeq
\[
{\cal L}_I=\lambda[\psid_+(\psid_++\psi_+)\psi_+
+(+ \to -)]
-2\lambda\psid_c\psi_c(\psid_+
+\psi_++\psid_-+\psi_-)\]\beq
+\sqrt{2}\lambda(\psid_c\psi_+\psi_-+\psid_+\psid_-\psi_c)
+\sqrt{2}\lambda\psid_c(\psid_c+\psi_c)\psi_c.\label{li}\eeq
\beq
{\cal L}_e=\sum_i(J^\dagger_i\psi_i+J_i\psid).\label{le}\eeq
In the model originally $\ep_\pm=-\ep_c=-1$. To separate cut propagators
we multiply each of them
by $\zeta$ and so take
\beq
\ep_\pm=-1,\ \ \ep_c=\frac{1}{\zeta}.\label{ep}\eeq
So the contribution to the action from $n$ cut propagators will
be proportional to $\zeta^n$.
The external currents are
\beq
J_\pm=\frac{1}{\sqrt{2}}J_c=-g\delta(y),\ \
J^\dagger_\pm=\frac{1}{\sqrt{2}}J^\dagger_c=-f\delta(Y-y).\label{ext}\eeq
The signs of $J$ and $J^\dagger$ can be understood from the
comparison with RGM in the previous section,
Here and in the following
$K=\overleftrightarrow{\pd}_y/2-\mu$ and
$K_\pm=\pm\pd_y-\mu.$.
As explained before we neglect space derivatives considering actually an
one-dimensional model depending on dimensionless $g$ and $f$ as
parameters. So the model is identical to RGM but with pomerons split in cut and
uncut, right and left.
Relation of the parameters  to the original dimensionful $g,f$ and the
constant $\lambda$ is discussed in ~\cite{braun}.

Probabilities to find $n$ cut
pomerons are proportional to the contribution of the $n$-th
power in the expansion in powers of $\zeta$. However the sign of
this contribution is generally unknown. Since in any case its
magnitude characterizes the  relative weight of the contribution from
$n$ cut pomerons, we assume that the probability to have $n$ cut
pomerons is given by the modulus
\beq
P_n=N\frac{1}{n!}\Big|\frac{d^nA}{d\zeta^n}\Big|_{\zeta=0}.
\label{prob}\eeq
where the normalization factor is determined by the condition
that the probabilities sum to unity. This definition guarantees
that all $P(n)$ are positive and not greater than unity.

\section{Fan diagrams: no fusion}
\subsection{The Lagrangian and equations of motion}
In the general case action is rather complicated. To start
we shall consider the fan approximation, The  fan Lagrangian is obtained from
(\ref{li}) by dropping terms of the second order in $\psid$.
So
\beq
{\cal L}_{fan}=\sum_i\ep_i\psid_iK\psi_i+\cl_I
+\sum_i(J^\dagger_i\psi_i+J_i\psid_i),\label{lcfan}\eeq
where the interaction part is
\beq{\cal L}_I=
\lambda(\psid_+\psi^2+\psid_-\psi^2_-)
+\sqrt{2}\lambda\psid_c\psi^2_c
-2\lambda\psi_c\psid_c(\psi_++\psi_-)
+\sqrt{2}\lambda\psid_c\psi_+\psi_+.\label{lintfan}\eeq
Note that $\cl_I$ is linear in $\psid_i$, so that
\beq
\sum_i\psid_i\frac{\delta\cl_I}{\delta\psid_i}=\cl_I.\label{lin}\eeq

Variation over $\psi$ and $\psid$ gives the equations of motion.
\beq
\ep_{\pm} K_+\psi_{\pm}=-\frac{\delta\cl_I}{\delta\psid_{\pm}}
-J_{\pm}
=-\lambda\psi_{\pm}^2-J_{\pm},\label{eqmf1}\eeq
\beq\ep_cK_+\psi_c=-\frac{\delta\cl_I}{\delta\psid_{\pm}}-J_c=
-\sqrt{2}\lambda\psi^2_c
+2\lambda\psi_c(\psi_++\psi_-)
-\sqrt{2}\lambda\psi_+\psi_- -J_c.\label{eqmf2}\eeq
From these equations we find the initial condition at $y=0$
\beq
\psi_{\pm}(0)=-g,\ \ \psi_c(0)=\sqrt{2}\zeta g.\label{ini0}\eeq
Passing to the action we note that with the fields satisfying
the equation of motion
\[\cl_{fan}^{eqm}=\sum_i\psid_i\Big(-\frac{\pd\cl_I}{\pd\psi_i}-J_i\Big)
+\cl_I
+\sum_i (J^\dagger_i\psi_i+J_i\psid_i)\]\[=
-\cl_I-\sum_iJ_i\psid_i
+\cl_I
+\sum_i (J^\dagger_i\psi_i+J_i\psid_i)=
\sum_i J^\dagger_i\psi_i.\]
Integrating over $y$ and taking into account that our $\cal{L}$
has actually to be taken with the minus sign we finally get
\beq
A(Y)=f\Big(\psi_+(Y)+\psi_-(Y)+\sqrt{2}\psi_c(Y)\Big).
\label{actfin}\eeq

Note that at $\lambda=0$ the dependence of $\zeta$ comes only from
$\psi_c(Y)$ and gives twice the expected result
$gf\exp(\mu Y)$. So one concludes that
factor 1/2 is to be added (it is also added in
~\cite{cm1,cm2} taking into account that $A$ refers to the
discontinuity $2{\rm Im\,}{\cal A}$
rather than to ${\rm Im\,}{\cal A}$). For these reasons here and later
we consider $A(Y)/2$ as the generating function of the cut pomeron
probability,

From (\ref{eqmf1}) we find
that $\psi_+=\psi_-=\psi$. The equation for $\psi$
with $\ep=-1$ is
 the standard  fan evolution equation  with both $\lambda$ and $g$
 taking opposite signs:
\beq
\dot{\psi}=\mu\psi+\lambda\psi^2\label{faneq}\eeq
with the initial condition
\[\psi(0)=-g.\]
Its solution is (see Appendix 1.)
\beq
\psi(y)=-\frac{ge^{\mu y}}{1+
\frac{g\lambda}{\mu}\Big(e^{\mu y}-1\Big)}.
\label{fanf}\eeq
It does not depend on $\zeta$.

The equation for $\psi_c$ is more natural but more complicated
\beq\dot{\psi}_c=\mu\psi_c+\zeta\Big(-\sqrt{2}\lambda\psi_c^2
+4\lambda\psi_c\psi-\sqrt{2}\lambda\psi^2\Big)\label{eqc}\eeq
with the initial condition
\[\psi_c(0)=\sqrt{2}\zeta g.\]
In this equation $\psi(y)$ is the known function (\ref{fanf}).
If $\zeta=0$ the solution is obviously $\psi_c=0$. Accordingly
we can present $\psi(\zeta)=\zeta\phi(\zeta)$. The equation for
 $\phi$ is
\beq\dot{\phi}=\mu\phi-\sqrt{2}\zeta^2\lambda\phi^2
+4\zeta\lambda\phi\psi-\sqrt{2}\lambda\psi^2\label{eqc1}\eeq
with the initial condition
\[\phi(0)=\sqrt{2} g.\]
This  equation has a structure.
\beq\dot{\phi}=
a+b\phi+c\phi^2\label{eqc2}\eeq
where
\[a=-\sqrt{2}\lambda\psi^2,\ \ b=b_0+b_1\zeta,\ \ b_0=\mu,
\ \ b_1= 4\lambda\psi,\ \
c=-\sqrt{2}\lambda\zeta^2.\]

\subsection{Fan probabilities}

Action $A$ is given by (\ref{actfin}). One can drop $\psi_\pm$
in it, since they do not depend on $\zeta$. Then one finds $A(\zeta=0)=0$.
Accordingly  we develop $A$ in powers of $\zeta$
\beq A(\zeta)=\sum_{n=1}A_n\zeta^n\label{an}.\eeq
Cut pomeron probabilities are
\beq
P_n=N|A_n|,\ \ N^{-1}=\sum_{n=1}|A_n|.\label{proban}\eeq
Calculations show that in the fan case all $A_n$ turn out to be
positive, so that the sign of modulus is not needed.
However this is only a peculiarity of fans: in the general case
considered later, this is not true and the modulus sign is
essential.

In  terms of $\phi$
\[ A(Y)=\frac{1}{\sqrt{2}}\zeta\phi(Y).\]
We develop $\phi(\zeta)$ in the vicinity of
$\zeta=0$
\[\phi(\zeta)=\sum_{n=0}\gamma_n\zeta^n.\]
We use
\beq\zeta^k\phi(\zeta)=\sum_{n=0}\gamma_n\zeta^{n+k}=
\sum_{n=0}\gamma_{n-k}\zeta^n\label{kchi}\eeq
assuming that $\gamma_n=0$ for $n<0$.
We find
\[P_n(Y)=\frac{1}{\sqrt{2}}Nf\gamma_{n-1}(Y),\ \ n\geq 1.\]

One can construct evolution equations for $\gamma_n(y)$ from
(\ref{eqc2}).
Using (\ref{kchi}) we get
\beq
\dot{\gamma}_n=b_0\gamma_n+b_1\gamma_{n-1}
+c\eta_{n-2}+a\delta_{n0},
\label{evolgam0}\eeq
or explicitly
\beq
\dot{\gamma}_n=\mu\gamma_n+4\lambda\psi\gamma_{n-1}
-\sqrt{2}\lambda\eta_{n-2}-\sqrt{2}\lambda\psi^2\delta_{n0},
\label{evolgam}\eeq
where
\[\eta_n=\sum_{m=0}^n\gamma_m\gamma_{n-m},\]
with the initial condition
\beq
\gamma_n(0)=\sqrt{2}g\delta_{n0}.\label{inigam}\eeq
This set  of equations is apt for numerical solution.

\subsection{Numerical solution}
We carried out numerical calculations of
cut pomeron probabilities $P_n$ and the following entropy for
rapidities $Y$ up to 30. As to the parameters,
we chose them to be within values customary
taken for the RGM in the approximation of zero transverse dimensions
imitating the fixed impact parameter approach appropriate when
pomeron loops are neglected. As mentioned, relation of these parameters to
those in the realistic world of two transverse dimensions is not
direct and not well established (see ~\cite{braun}), to say
nothing of rather
poor knowledge of the former from the data. For this reason our
parameters and the following results are to be understood mostly
from the illustrative point of view.

Without transverse dimensions the parameters are dimensionless.
We took $g=f=0,1$ and "mass" $\mu=0.1$ to correspond to the observed
growth of the cross-sections. Calculation show that the probabilities
strongly depend on the value of the triple pomeron coupling  $\lambda$.
It turns out that at $\lambda>0.3$   coefficients $\gamma_n(Y)$
grow exponentially with $n$ achieving values of many orders at $Y>10$.
As a result after normalization the probabilities become
practically zero
at finite $n$ concentrating at their maximal value taken into account.
This actually means that probabilities cannot be defined once
$\lambda $ is that high. For this reason in our calculations we
considered two values $\lambda=0.1$ and $\lambda=0.2$.
The maximal number of $n=n_{max}$  was taken
from 40 to 3200. We found that $P_n$ for $n\leq 60$ are well described
already at $n_{max}=60$. As to the entropy, with $\lambda=0.1$
stable results are obtained with the same $n_{max}=60$. However
with $\lambda=0.2$ the sufficient $n_{max}$ lies above 2400.
Comparison  shows the trend with the growth of $\lambda$
and the trouble which arises when it is too high.

Our results for the probabilities and entropy for $\lambda=0.1$ and
$\lambda=0.2$ are presented in Fig. 1 and Fig. 2 respectively.

\begin{figure}
\begin{center}
\epsfig{file=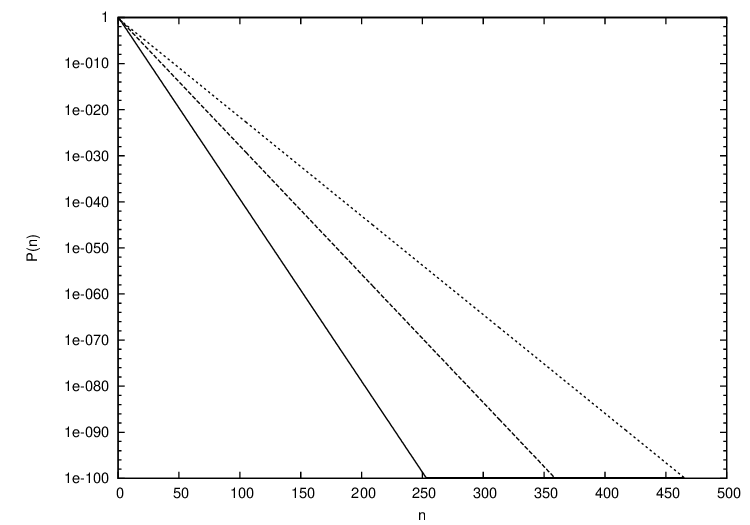, width=8 cm}
\epsfig{file=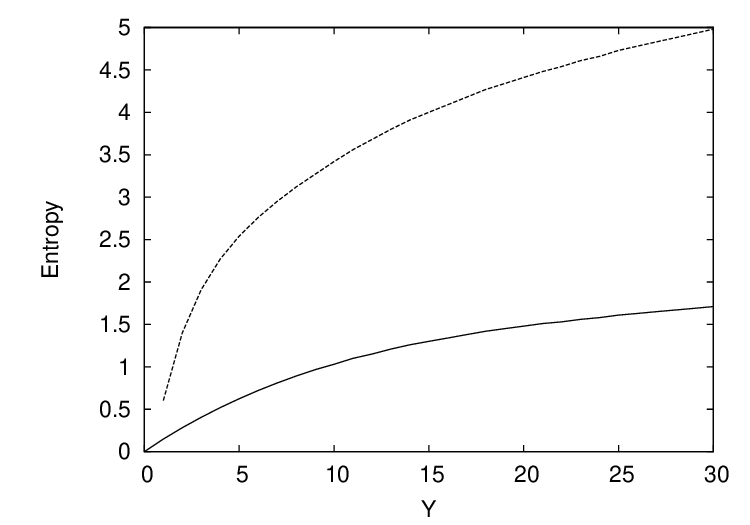, width=8 cm}
\caption{Left panel: Probabilities $P_n$ for $\lambda=0.1$.
Curves from bottom to top correspond to rapidities $Y=10, 20$ and 30.
Right panel, lower curve: the entropy from $P_n$, upper  curve --
from $P^{prod}_n$.}
\end{center}
\label{fig1}
\end{figure}
\begin{figure}
\begin{center}
\epsfig{file=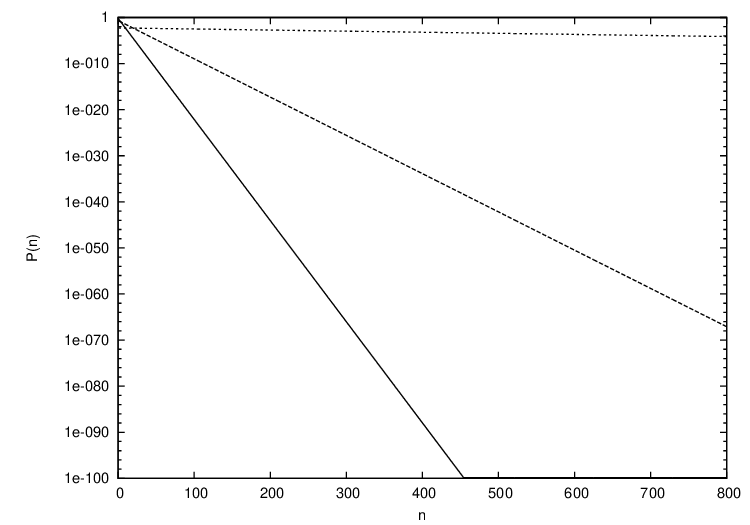, width=8 cm}
\epsfig{file=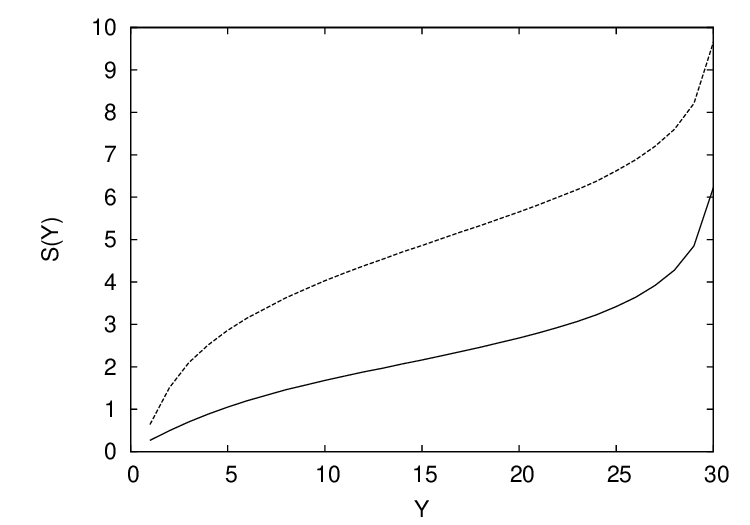, width=8 cm}
\caption{Left panel: Probabilities $P_n$ for $\lambda=0.2$.
Curves from bottom to top correspond to rapidities $Y=10, 20$ and 30.
Right panel, lower curve:   the entropy from $P_n$, upper  curve --
from $P^{prod}_n$.}
\end{center}
\label{fig2}
\end{figure}
In both cases with a very good precision the probability as a function of $n$ can be described
by the exponential
\beq
P_n(Y)=Ce^{-n\Delta(Y,\lambda)},\ \ C=e^{\Delta(Y,\lambda)}-1.
\label{pyn}\eeq
The exponent $\Delta(Y,\lambda)$ as a function of rapidity is
shown in Fig. 3 for $\lambda=0.1$ and 0.2,
\begin{figure}
\begin{center}
\epsfig{file=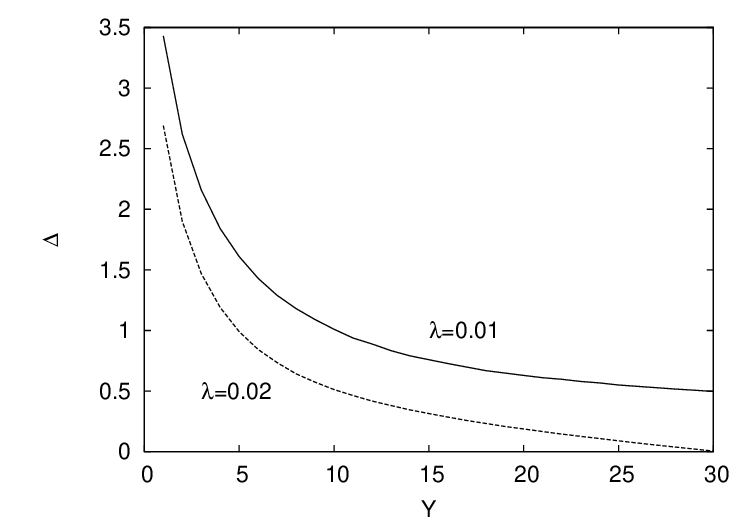, width=8 cm}
\caption{Slope $\Delta$ in the $n$ dependence of $P_n$ as a function
of rapidity with $\lambda=0.1$ (the upper curve) and $\lambda=0.2$
(the lower curve)}
\end{center}
\label{fig3}
\end{figure}
With greater $\lambda$ the exponent $\Delta$ becomes negative,
so that the probabilities become non-normalizable.

The entropy is growing with $Y$ in both cases, faster and to greater
values at $\lambda=0.2$.
With $\lambda=0.1$ the behavior of $S(Y)$ is simple
and proportional to $\ln Y$:
\[S(Y)\sim 0.6 \ln Y .\]
However the picture with $\lambda=0.2$ is more complicated.
At $3\leq Y\leq 20$ the entropy is practically linear in $Y$:
$S(Y)\sim 0.1 Y$. But at $Y\geq 20$ it begins to grow much faster,
rather as $Y^{3/2}$ indicating  approach to the evolution
breakdown.

One can use the found exponential dependence of $P_n$ (\ref{pyn})
to find a simple expression for the entropy,
Indeed with (\ref{pyn})
\beq
S=-\sum_{n=1}P_n\ln P_n=-\sum_{n=}P_n(\ln C-\Delta n)=
-\ln\Big(e^\Delta-1\Big)+\frac{\Delta}{1-e^{-\Delta}}.
\label{ent2}\eeq
In this expression the exponents $\Delta(Y,\lambda)$ carry the
$(Y,\lambda)$ dependence of the entropy.

With (\ref{pyn}) one can try to find the physically significant
probability $P^{prod}_n$ for production of $n$ particles. To do this
one has to convolute  probability $P_m$ to find $m$ cut pomerons
with the probability to find $n$ particles produced from a single
cut pomeron. Taking the latter to be Poissonian we obtain
\beq
P^{prod}_n=\frac{C}{n!}\sum_{m=1}(jm)^ne^{-jm}e^{-\Delta m}
\label{pprod}\eeq
where $j=cY$ and $c=1$ is the multiplicity per unit rapidity for
production from a single pomeron. For large $n$ to  estimate the sum we can approximate it by
the integral to get
\[P^{prod}_n=\frac{C}{n!}\int_1^\infty dm (jm)^ne^{-m(j+\Delta)}
=\frac{C}{n!(j+\Delta)}\Big(\frac{j}{j+\Delta}\Big)^n
\Gamma(n+1,j+\Delta)\]
where
\[\Gamma(n,x)=\int_x^\infty dt t^{n-1}e^{-t}\]
is the lower incomplete  gamma-function.
At large $n>j+\Delta$ we have $\Gamma(n+1,j+\Delta)\simeq n!$.
Taking into account that with $c=1$ $j=Y>>\Delta$ we can write
\beq
P^{prod}_n=\frac{C}{j+\Delta}\Big(\frac{j}{j+\Delta}\Big)^n=
\frac{C}{j+\Delta}\exp(-n\ln(1+\Delta/j)\simeq
\frac{C}{j+\Delta}e^{-n\Delta/j},\label{pasy}\eeq
that is the same exponential behavior as for cut pomerons
only with $\Delta$ diminished by factor $j=Y$
\beq
\Delta^{prod}(Y,\lambda)=\frac{\Delta(Y,\lambda)}{Y}\label{dprod}\eeq

However this estimate is too crude  for moderate $n$,
Exact summation in (\ref{pprod}) gives the probabilities significantly
larger than for cut pomerons $P_n$.  To illustrate this point we
compare $P^{prod}$ and $P$ for $Y=20$ and $\lambda=0.1$ and 0.2
in Fig.4.
\begin{figure}
\begin{center}
\epsfig{file=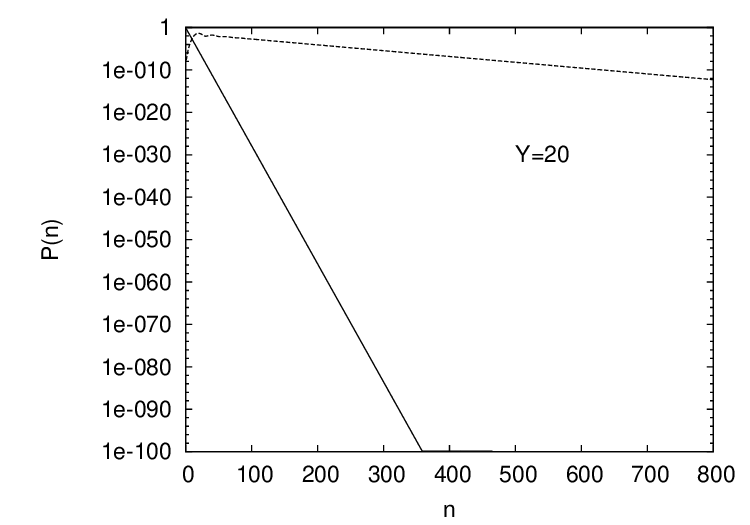, width=8 cm}
\epsfig{file=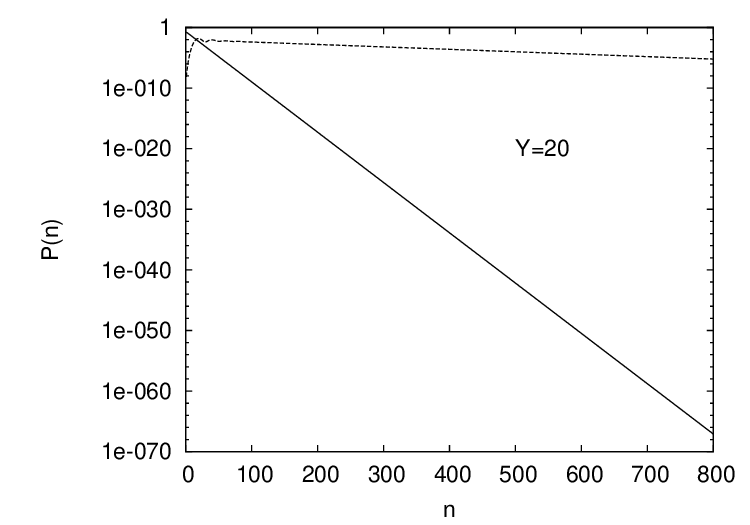, width=8 cm}
\caption{Production probabilities $P^{prod}_n$
(upper curves) vs
cut pomeron ones $P_n$ (lower curves) at $y=20$
for $\lambda=0.1$ (left panel) and $\lambda=0.2$ (right panel)}
\end{center}
\label{fig4}
\end{figure}
Actually the behavior of $P^{prod}_n$ with $n$ is more complicated than of
$P_n$. At first $n<100$ $P^{prod}_n$ grow but afterwards start to diminish
practically exponentially indeed, with the slope considerably smaller than
$\Delta$ for $P(n)$. In fact at $Y=10,20,30$ the slopes  for
$P_n$ are approximately
\[ 0.918, 0640,\ 0.414\ \  {\rm for}\ \lambda=0.1
\ \ {\rm and}\ \ 0.506,\ 0.186,\ 0.00522 \ \ {\rm for} \
\ \lambda=0.2,\]
whereas for $P^{prod}_n$ we get crudely
\[ 0.088, 0.30,\ 0.0.014\ \  {\rm for}\ \lambda=0.1
\ \ {\rm and}\ \ 0.050,\ 0.0095,\ <0.0001 \ \ {\rm for}\
\ \lambda=0.2.\]
We observe  that these latter values agree with our estimation
$\Delta/Y$ in (\ref{pasy}).

Note that summing $P^{prod}_n$ (\ref{pprod}) for all $n\geq 1$ we
get the probability for all inelastic events
\[P^{inel}=\sum_{n=1}P^{prod}_n=
C\sum_{m=1}\Big(e^{jm}-1\Big)e^{-jm}e^{-\Delta m}
=1-\frac{e^\Delta-1}{e^{\Delta+j}-1}.\]
As expected it is less than unity. the difference
corresponds to the contribution of the elastic cross-section.
\beq
P^{el}=P^{prod}_0=
\frac{e^\Delta-1}{e^{\Delta+j}-1}.\label{pel}\eeq

The wider distribution $P^{prod}$ leads to
significantly larger values for production  entropy $S^{prod}$.
It is shown in Figs. 1 and 2 by upper curves in the right panels.
Note that due to a long tail in the $n$-distribution
calculation of the entropy by direct summation over $n\leq n_{max}$
requires
quite large $n_{max}$, its value  growing with $Y$
and reaching 80000 for $y=30$ and $\lambda=0.2$,  close to the
breakdown of the probabilistic treatment. Better tactic appears to be
to separate summation to moderate $n<n_1$ and do summation over all
larger $n$ analytically using the approximate
asymptotic (\ref{pasy}). In this way quite good results for
the entropy at $\lambda=0.1$ and $Y<30$
are obtained already with $n_1=200$. However at $\lambda=0.2$
and $Y$ close to its upper limit 30 use of approximate (\ref{pasy})
leads to loss of precision reaching 20\% at $y=30$.

It is instructive to compare our distribution in cut pomerons
with the probabilities customary associated with the  one-dimensional
toy model (TRGM), which is in fact our model in which  pomerons are not separated
in cut and uncut.  In  TRGM the found
probabilities to
find $n$ pomerons and the following entropy turn out to be
independent of all couplings and depend only on $\mu$. They are
(see e.g. \cite{braun})
\beq
P^{toy}_n(Y)=e^{-\mu Y}\Big(1-e^{-\mu Y}\Big)^{n-1}\label{ptoy}\eeq
and
\beq
S^{toy}(Y)=\mu Y-\Big(e^{\mu Y}-1\Big)\ln\Big(1-e^{-\mu Y}\Big).
\label{enttoy}\eeq
As we see the behavior of the probabilities is powerlike and so
quite similar  to our asymptotic behavior (\ref{pasy}).
However one notes two important differences. One is that this similarity
is restricted to large values of $n$. The behavior at low $n$ and as
a consequence  normalizations are quite different. The second more
important difference is that our factor $j/(j+\Delta)=Y/(Y+\Delta)$
depends in a more complicated way on rapidity than factor $1-e^{-\mu Y}$.
In particular, exponent $\Delta$ is $Y$-dependent and turns negative
with $Y$ greater than sone critical value $Y_c$ when the probabilistic
interpretation becomes impossible.
Because of that our entropy exists only in a limited
energy interval $Y<Y_c$ and behaves very differently  from
(\ref{enttoy}) in this interval. At
 $\lambda=0.1$  and at $\lambda=0.2$ (nearly maximal allowed value)
 for $Y<20$ it is approximately linear in $\ln Y$.
At $\lambda=0.2$ our entropy blows up at $y\sim 20$ and its
behavior is close to $Y^{3/2}$

So the net lesson we get from the study of fans is that the
probabilities can be defined  only within a restricted domain of
variables $(Y,\lambda)$ determined by the condition
\[\Delta(Y,\lambda)>0\]
Remarcably the same conclusion can be deduced from a crude picture for
cut ponerons in the fan configuration following from its approximate
structure and naive interpretation of pomerons, Appendix 2. However
the analytic results amenable in  this picture are naturally in
disagreement with our numerical ones found in the rigorous treatment.

\section{Full model: splitting plus fusion}
\subsection{Action}
The full Lagrangian is given by Eqs.
(\ref{lc}), (\ref{l0}) (\ref{li}) and (\ref{le}).
We start from  equations of motion. Equating variation of the Lagrangian
in fields to zero we get
\[\ep_\pm K_+\psi_\pm=-\lambda(\psi_\pm^2+2\psid_\pm\psi_\pm)
+2\lambda\psid_c\psi_c-\sqrt{2}\lambda \psid_\mp\psi_c-J_\pm,\]
\[\ep_cK_+\psi_c=-\sqrt{2}\lambda (\psi_c^2+2\psid_c\psi_c)
+2\lambda\psi_c(\psid_++\psi_++\psid_-+\psi_-)
-\sqq\lambda\psi_+\psi_--J_c\]
and for conjugate fields
\[\ep_\pm K_-\psid_\pm=-\lambda({\psid_\pm}^2+2\psid_\pm\psi_\pm)
+2\lambda\psid_c\psi_c-\sqq\lambda\psid_c\psi_\mp-J_\pm^\dagger,\]
\[\ep_c K_-\psid_c=-\sqq \lambda({\psid_c}^2+2\psid_c\psi_c)
+2\lambda\psid_c(\psid_++\psi_++\psid_-+\psi_-)-\sqq\lambda\psid_+\psid_-
-J_c^\dagger.\]

To build the action we have to take  ${\cal L}_0$ on the equations of motion.
We find terms (1,2,3) for parts $(+,-,c)$ respectively
\[(1)=\psid_+[-\lambda(\psi_+^2+2\psid_+\psi_+)+2\lambda\psid_c\psi_c
-\sqq\lambda\psid_-\psi_c-J_+],\]
\[(2)=\psid_-[-\lambda(\psi_-^2+2\psid_-\psi_-)+2\lambda\psid_c\psi_c
-\sqq\lambda\psid_+\psi_c-J_+],\]
\[(3)=\psid_c[-\sqq\lambda(\psi_c^2+2\psid_c\psi_c)
+2\lambda\psi_c(\psid_++\psi_++\psid_-+\psi_-)-
\sqq\lambda\psi_+\psi_--J_c].\]
Summing this with ${\cal L}_I$ and ${\cal L}_e$ after numerous
cancelations one obtains the Lagrangian on the equation of motion.
It consists of two parts, external and interaction
\beq{\cal L}^{emo}={\cal L}^{emo}_e+{\cal L}^{emo}_I.\ \
{\cal L}^{emo}_e=\sum_iJ_i^\dagger\psi_i,\label{lemo}\eeq
where
\beq{\cal L}^{emo}_I=
-\lambda({\psid_+}^2\psi_++{\psid_-}^2\psi_-
+\sqq{\psid_c}^2\psi_c)
-\sqq\lambda\psi_c\psid_+\psid_-
+2\lambda\psid_c\psi_c(\psid_++\psid_-).\label{emoi}\eeq
The action is the integral over $y$ with the minus sign
\beq A=f\Big(\psi_+(Y)+\psi_-(Y)+\sqq\psi_c(Y)\Big)-
\int_0^Ydy{\cal L}^{emo}_I(y).\label{actgc}\eeq
or alternatively
\beq A=g\Big(\psid_+(0)+\psid_-(0)+\sqq\psid_c(0)\Big)-
\int_0^Ydy{\cal L}^{emo}_I(y,\psi\leftrightarrow\psid)
.\label{actgca}\eeq

Note that according to ~\cite{cm1,cm2}  the action given by (\ref{actgc}) or (\ref{actgca})
contains redundant terms which should be subtracted. These are
terms in which only fields $\psi_+$ or only $\psi_-$  are coupled
to the target and terms in which only fields $\psid_+$ or only
$\psid_-$  are coupled to the projectile.
However analysis shows that these subtraction terms do not depend on $\zeta$
and so can be dropped (see Appendix 2.).

\subsection{Equations of motion. Probabilities}
Taking into account the values of $\ep_i$ the equations of motion
can be writhen in the form
\[\dot{\psi}_\pm=\mu\psi_\pm
+\lambda(\psi_\pm^2+2\psid_\pm\psi_\pm)
-2\lambda\psid_c\psi_c+\sqrt{2}\lambda \psid_\mp\psi_c+J_\pm,\]
\[\dot{\psi}_c=\mu\psi_c
+\zeta\Big[-\sqq \lambda({\psi_c}^2+2\psid_c\psi_c)
+2\lambda\psi_c(\psid_++\psi_++\psid_-+\psi_-)-\sqq\lambda\psi_+\psi_-
-J_c\Big]\]
and for conjugate fields
\[\dot{\psid}_\pm=-\mu\psid_\pm
-\lambda({\psid_\pm}^2+2\psid_\pm\psi_\pm)
+2\lambda\psid_c\psi_c-\sqq\lambda\psid_c\psi_\mp-J_\pm^\dagger,\]
\[\dot{\psid}_c=-\mu\psid_c+\zeta\Big[
\sqq \lambda({\psid_c}^2+2\psid_c\psi_c)
-2\lambda\psid_c(\psid_++\psi_++\psid_-+\psi_-)+\sqq\lambda\psid_+\psid_-
+J_c^\dagger\Big].\]
This  system of coupled equations should be solved under conditions
which follow from the form of external currents and the property
for the fields to vanish outside the region $0<y<Y$:
\[-\psi_\pm(0)=\frac{1}{\sqq\zeta}\psi_c(0)=g,\ \
-\psid_\pm(Y)=\frac{1}{\sqq\zeta}\psid_c(Y)=f.\]

From  the equations and boundary conditions we conclude:
1) $\psi_+=\psi_-=\psi$ and $\psid_+=\psid_-=\psid$: 2) $\psi_c$ and
$\psid_c$ are proportional to $\zeta$. So we can put
$\psi_c=\zeta\phi$ and $\psid_c=\zeta\phid$. With this the final equations
become
\[\dot{\psi}=
\mu\psi+\lambda(\psi^2+2\psid\psi)-2\lambda\zeta^2\phid\phi
+\sqq\zeta\lambda\phi\psid,\]
\[\dot{\phi}=\mu\phi-\sqq\zeta^2\lambda(\phi^2+2\phid\phi)
+4\zeta\lambda\phi(\psid+\psi)-\sqq\lambda\psi^2,\]
\[\dot{\psid}=
-\mu\psid-\lambda({\psid}^2+2\psid\psi)+2\lambda\zeta^2\phid\phi
-\sqq\zeta\lambda\phid\psi.\]
\beq\dot{\phid}=-\mu\phid+\sqq\zeta^2\lambda({\phid}^2+2\phid\phi)
-4\zeta\lambda\phid(\psid+\psi)+\sqq\lambda{\psid}^2.\label{eqmo1}\eeq
with $\zeta$-independent boundary conditions
\[\psi(0)=-g,\ \ \phi(0)=\sqq g,
\ \ \psid(Y)=-f,\ \ \phid(Y)=\sqq f.\]

In fields $\psi$ and $\phi$ the action takes the form
\beq A=f\Big(2\psi(Y)+\sqq\zeta\phi(Y)\Big)-
\int_0^Ydy{\cal L}^{emo}_I(y),\label{actgc1}\eeq
where
\[{\cal L}^{emo}_I=
-2\lambda{\psid}^2\psi
-\sqq\zeta^3\lambda{\phid}^2\phi
-\sqq\zeta\lambda\phi{\psid}^2)
+4\zeta^2\lambda\phid\phi\psid.\]

 Probabilities are given by the modulus of coefficients  $A_n$ in
the development
of $A$ in powers of $\zeta$ (\ref{an}). We express them via analogous
coefficients for $\phi$ and $\psi$:
\[\psi(\zeta)=\sum_{n=0}\alpha_n\zeta^n,\ \
\phi(\zeta)=\sum_{n=0}\gamma_n\zeta^n,\ \
\psid(\zeta)=\sum_{n=0}\bal_n\zeta^n,\ \
\phid(\zeta)=\sum_{n=0}\bga_n\zeta^n.\]
We introduce function
\beq
F_3(n,\alpha,\beta,\gamma)=\sum_{k=0}^n\alpha_k\sum_{m=0}^{n-k}\beta_m\gamma_{n-k-m}
\label{ff3}\eeq
where $\alpha,\beta$   and $\gamma$ are arrays $\alpha_n,\ \beta_n$
and $\gamma_n$, $n=1,2,...$
By  definition $F_3=0$ for negative $n$.
Then in terms of this function
\[A_n=f\Big(2\alpha_n(Y)+\sqq\zeta\gamma_{n-1}(Y)\Big)
-\int_0^Ydy
\Big[-2\lambda  F_3(n,\bal,\bal,\alpha)\]\[
-\sqq\lambda F_3(n-3,\bga,\bga,\gamma)
-\sqq\lambda
F_3(n-1,\gamma,\bal,\bal)
+4\lambda F_3(n-2,\bga,\gamma,\bal)\Big].\]

It remains to construct equations of motion for  coefficients
$\alpha$ and $\gamma$. We introduce another function which couples
a pair of functions to give the coefficient in the expansion in
powers of $\zeta$
\beq
F_2(n,\alpha,\beta)=\sum_{k=0}^n\alpha_k\beta_{n-k}
\label{ff2}\eeq
and by definition $F_2=0$ for negative $n$,
Developing equations (\ref{eqmo1}) in powers of $\zeta$ we get
\[\dot{\alpha}_n=\mu\alpha_n+\lambda\Big(F_2(n,\alpha,\alpha)+
2F_2(n,\bal,\alpha)\Big)
-2\lambda F_2(n-2,\bga,\gamma)+\sqq\lambda F(n-1,\gamma,\bal),\]
\[\dot{\gamma}_n=\mu\gamma_n -\sqq\lambda \Big(F_2(n-2,\gamma,\gamma)
+2F_2(n-2,\bga,\gamma)\Big)+4\lambda F_2(n-1,\gamma,\bal+\alpha)
-\sqq\lambda F_2(n,\alpha,\alpha),\]
\[\dot{\bal}_n=-\mu\bal_n -\lambda \Big(F_2(n,\bal,\bal)+
2F_2(n,\bal,\alpha)\Big)+2\lambda F_2(n-2,\bga,\gamma)
-\sqq\lambda F_2(n-1,\bga,\alpha),\]
\beq\dot{\bga}_n=-\mu\bga_n+\sqq\lambda\Big(F_2(n-2,\bga,\bga)
+2F_2(n-2,\bga,\gamma)\Big)-4\lambda F_2(n-1,\bga,\bal+\alpha)
+\sqq\lambda F_2(n,\bal,\bal).\label{eqmo2}\eeq

\subsection{Solution of the general equations}
Eqs. (\ref{eqmo2}) can be written in the compact form if we
define
\[\alpha_1=\alpha,\ \ \alpha_2=\gamma,\ \ \bal_1=\bal,\ \
\bal_2=\bga.\]
Then the equations are
\[\dot{\alpha}_i=H_i(\alpha,\bal),\ \
\dot{\bal}_i=\bar{H}_i(\alpha,\bal),\ \ i=1,2\]
with the boundary conditions
\[\alpha_i(0)=c_i g,\ \ \bal_i(Y)=c_if,\ \ c_1=1,\ \ c_2=\sqrt{2}.\]
To solve the equations one can apply the iteration procedure.
Let $\alpha^{(k)}$ and ${\bal}^{(k)}$ be the coefficients at the
$k$-th iteration. Then the iterative solution is to solve
at $k$th iteration the system of evolution equations in rapidity
\beq\dot{\alpha}_i^{(k)}=H_i(\alpha^{(k)},\bal^{(k-1)}),\ \
\dot{\bal}_i^{(k)}=\bar{H}_i(\alpha^{(k-1)},\bal^{(k)}),\ \ i=1,2,
\label{iter}\eeq
that is "the other" variable taken from the previous iteration.
At the first iteration $k=1$ one takes $\alpha^{(0)}=\bal^{0)}=0$.
One continues iterations until both $\alpha$ and
$\bal$ are stabilized.

In our calculations we took $\mu=g=f=0.1$ as for the fan case.
As to $\lambda$, our results have shown that for $Y\leq 30$ normalized $P_n$ are
only possible at quite small values $\lambda\leq 0.005$ (some 60
times smaller than in the fan case). Apart from this difference, it turned
out that in contrast  to the fan case coefficients $A_n$  change
sign with varying $n$, so that the modulus sign in (\ref{prob}) becomes
essential. With all that the modulus $|A|_n$ together with $P_n$
turn out to be quantities without significant discontinuities in $n$
oscillating with a small on the average amplitude around a smooth function of $n$.
This supports their definition as adequate probabilities.
At $\lambda\leq 0.005$ and $Y\leq 30$ solutions of the iterative
equations (\ref{iter})
are stabilized already with $n<n_{max}=160$. Solutions  $P_n$
at $Y=30$ are illustrated in Fig. 5 for $\lambda=0.001\div 0.005$.
\begin{figure}
\begin{center}
\epsfig{file=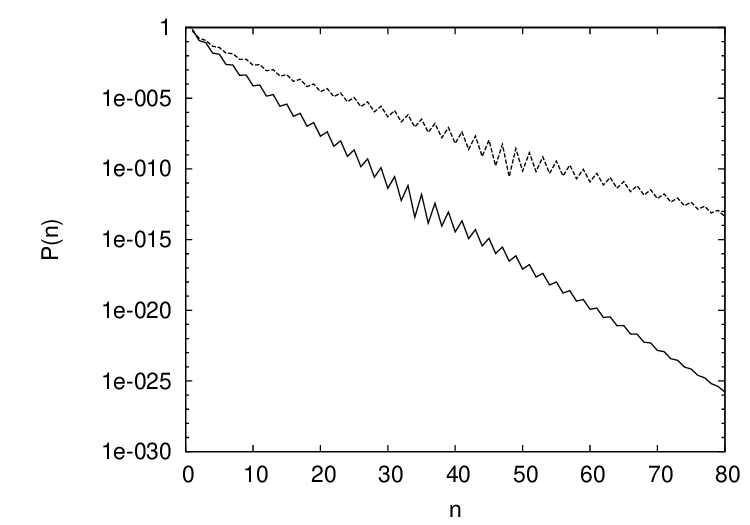, width=8 cm}
\epsfig{file=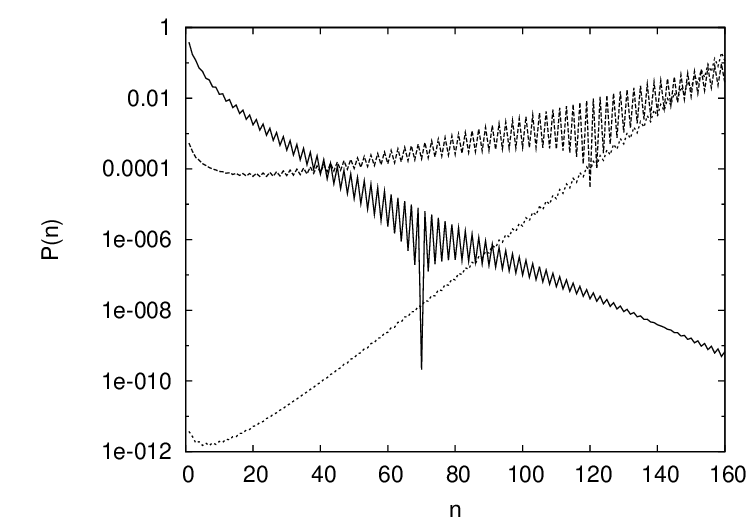, width=8 cm}
\caption{Probabilities $P_n$ as such at $Y=30$ for
$\lambda=0.001,0.002$ (left panel) and $\lambda=0.003,0.004,0.005$
(right panel). Curves diminishing faster correspond to lower
$\lambda$. The rising curve in the right panel corresponds to
$\lambda=0.005$}
\end{center}
\label{fig5}
\end{figure}
The same smoothed probabilities $P_n$ are shown in Fig. 6.
\begin{figure}
\begin{center}
\epsfig{file=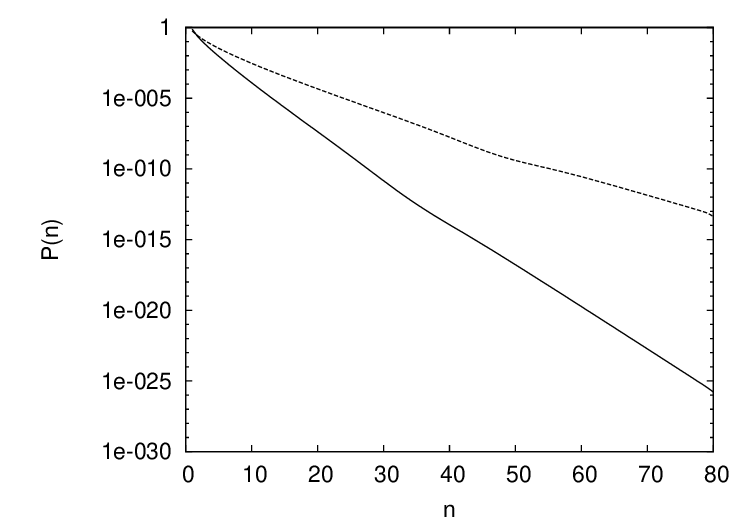, width=8 cm}
\epsfig{file=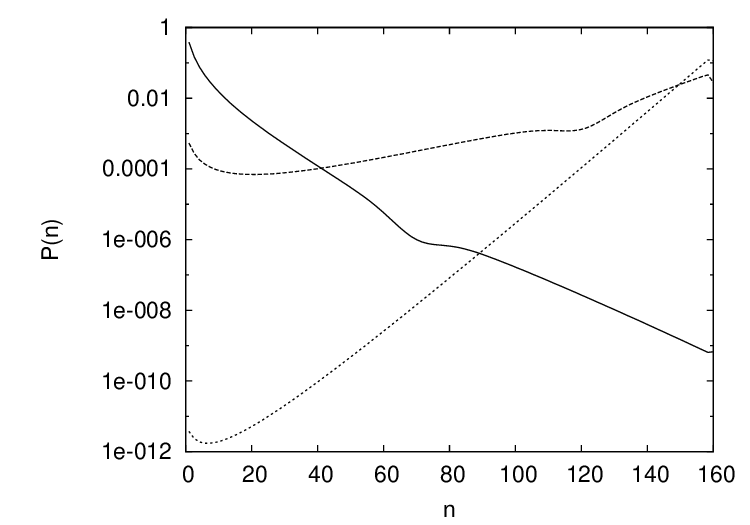, width=8 cm}
\caption{Smoothed probabilities $P_n$  at $Y=30$.
Notation of curves is the same as in Fig, 5}
\end{center}
\label{fig6}
\end{figure}
Results at $Y=10,20,30$ and $\lambda=0.001\div 0.04$ are shown in
Fig. 7.
\begin{figure}
\begin{center}
\epsfig{file=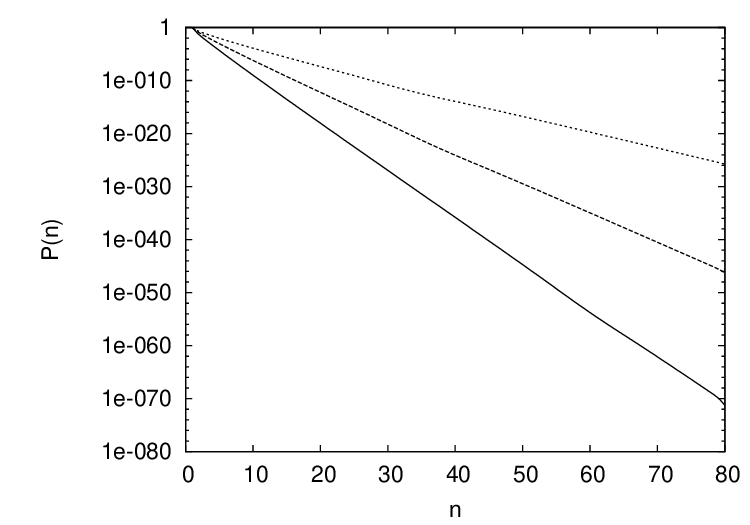, width=8 cm}
\epsfig{file=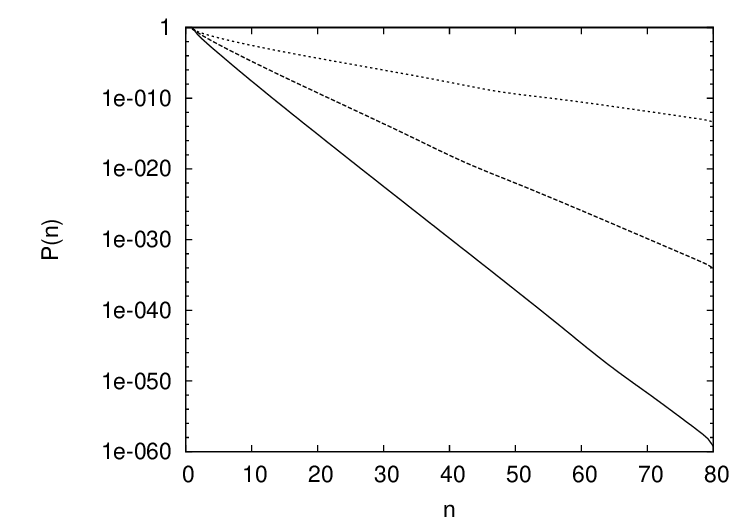, width=8 cm}
\epsfig{file=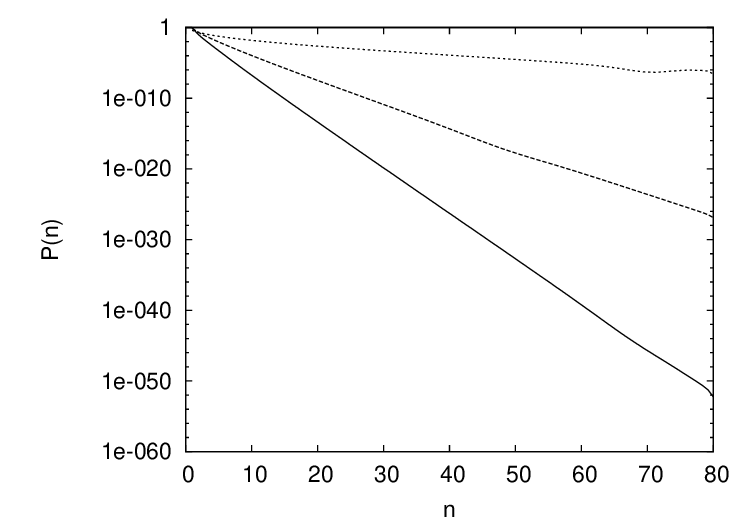, width=8 cm}
\epsfig{file=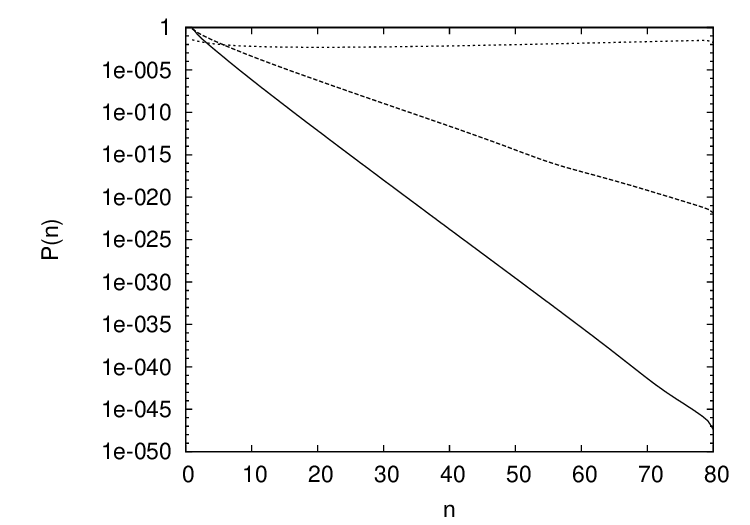, width=8 cm}
\caption{Probabilities $P_n$ (smoothed) at $Y=10,20.30$.
for $\lambda=0.001, 0.002$ (upper panels, left and right
respectively) and $\lambda=0.003, 0.004$(lower panels, left and right
respectively)}
\end{center}
\label{fig7}
\end{figure}
As for fan diagrams
they are well
described by exponentials
\[P_n=Ce^{-\Delta(Y,\lambda)n}\]
with the slope $\Delta(Y,\lambda)$ shown in Fig. 8.
\begin{figure}
\begin{center}
\epsfig{file=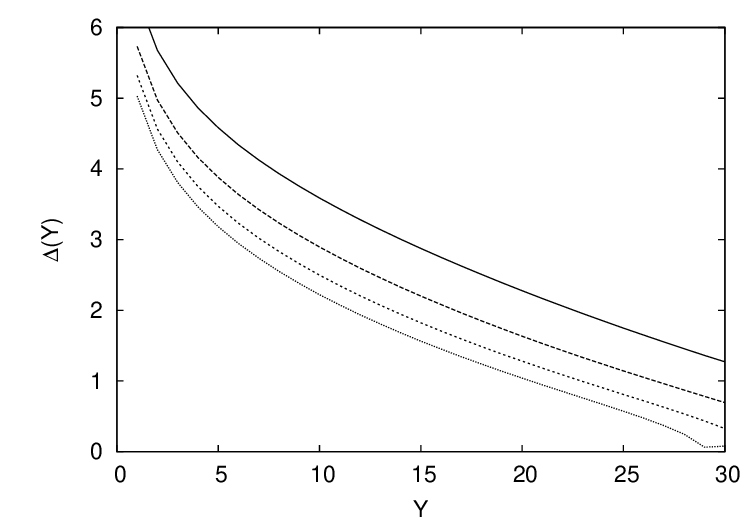, width=8 cm}
\caption{Slope $\Delta$ as a function of $Y$.
Curves from top to bottom correspond to
$\lambda=0.001,0.002,0.003,0.004$.}
\end{center}
\label{fig8}
\end{figure}

With the found solutions $P_n$ (unsmoothed) we obtained the entropy
for cut pomeron distribution shown in Fig. 9. Remarkably it
is somewhat smaller but grows much faster with
rapidity  (close to  $Y^{3/2}$) compared to the fan case
\begin{figure}
\begin{center}
\epsfig{file=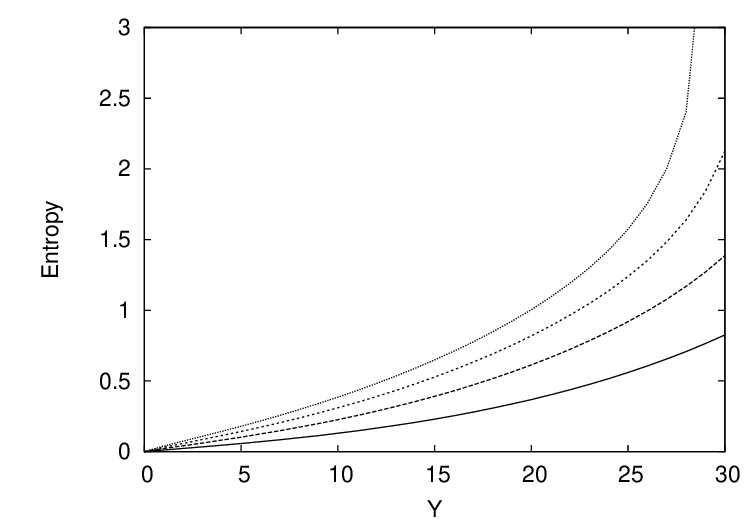, width=8 cm}
\caption{Entropy $S(Y)$ as a function of $Y$.
Curves from bottom to top correspond to
$\lambda=0.001,0.002,0.003,0.004$.}
\end{center}
\label{fig9}
\end{figure}

As for the fan case one can try to find the physically significant
probability $P^{prod}_n$ for production of $n$ particles,
convoluting the found $P_n$ with the Poissonian distribution of
particles  produced from a single pomeron, Eq, (\ref{pprod}).
Repeating our derivation for fans we find the asymptotical
behavior of $P^{prod}_n$ at large $n$ given by (\ref{pasy}),
that is the same exponential as for $P_n$ with the
diminished slope
$\Delta/Y$. The correct $P^{prod}$ for all $n$ are illustrated
for $Y=20$ in Fig. 10 where $P^{prod}_n$ are compared with $P_n$.
\begin{figure}
\begin{center}
\epsfig{file=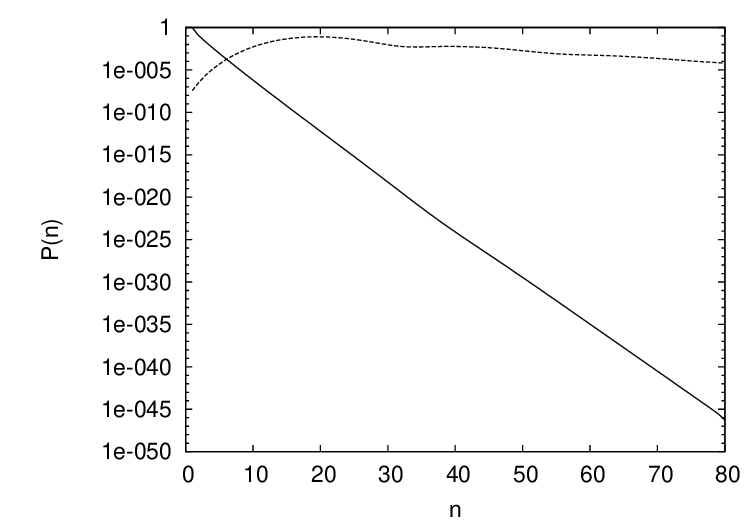, width=8 cm}
\epsfig{file=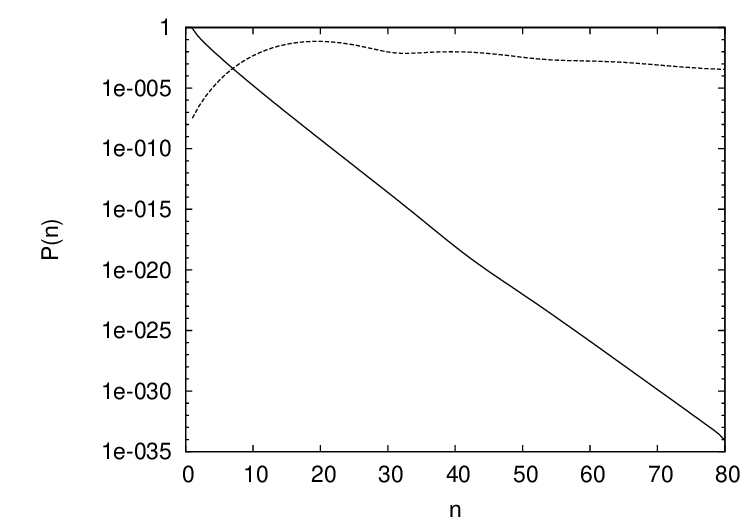, width=8 cm}
\epsfig{file=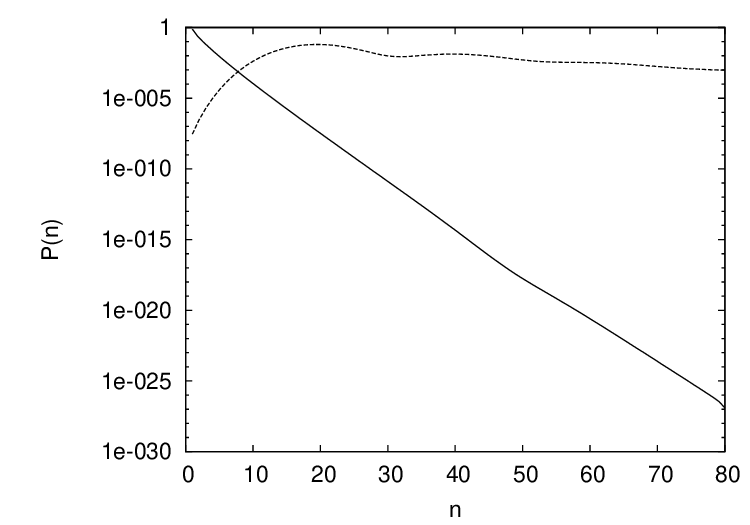, width=8 cm}
\epsfig{file=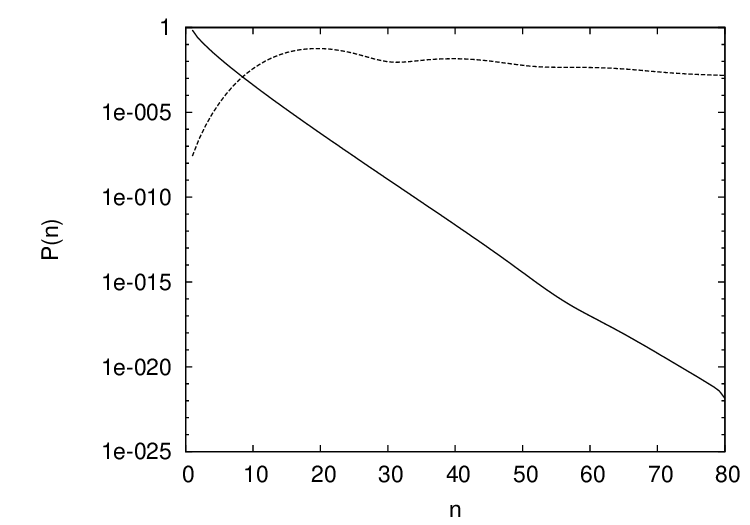, width=8 cm}
\caption{Production probabilities $P^{prod}_n$
(upper curves) vs
cut pomeron ones $P_n$ (lower curves) at $Y=20$
for $\lambda=0.001, 0.002$, (upper panels, left and right respectively)
and $\lambda=0.003,0.004$ (lower panels, left and right
respectively)}
\end{center}
\label{fig10}
\end{figure}

The entropy generated by the distribution $P^{prod}$ is shown
in Fig. 11.
\begin{figure}
\begin{center}
\epsfig{file=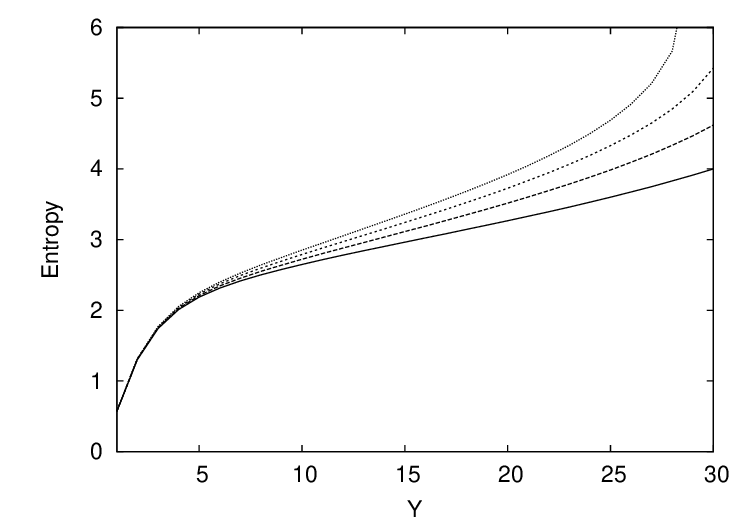, width=8 cm}
\caption{Entropy $S^{prod}(Y)$ generated by distribution
$P^{prod}$as a function of $Y$.
Curves from bottom to top correspond to
$\lambda=0.001,0.002,0.003,0.004$.}
\end{center}
\label{fig11}
\end{figure}
The wider distribution $P^{prod}$ leads to
significantly larger values for production  entropy $S^{prod}$
illustrated in Fig.  12.
\begin{figure}
\begin{center}
\epsfig{file=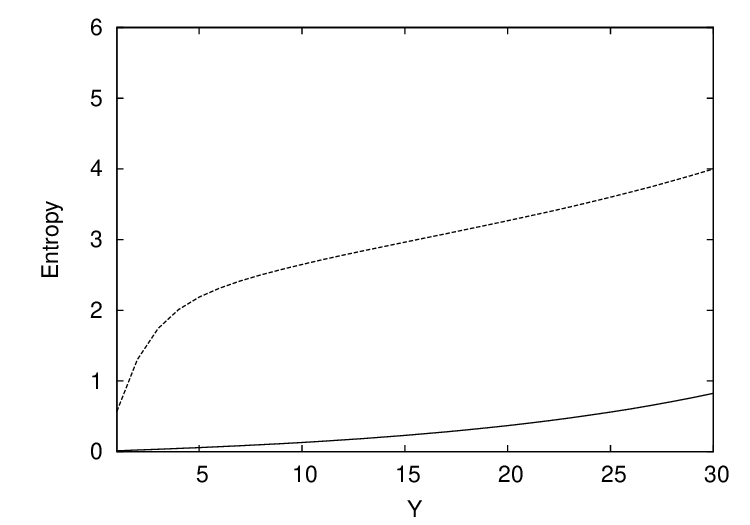, width=8 cm}
\epsfig{file=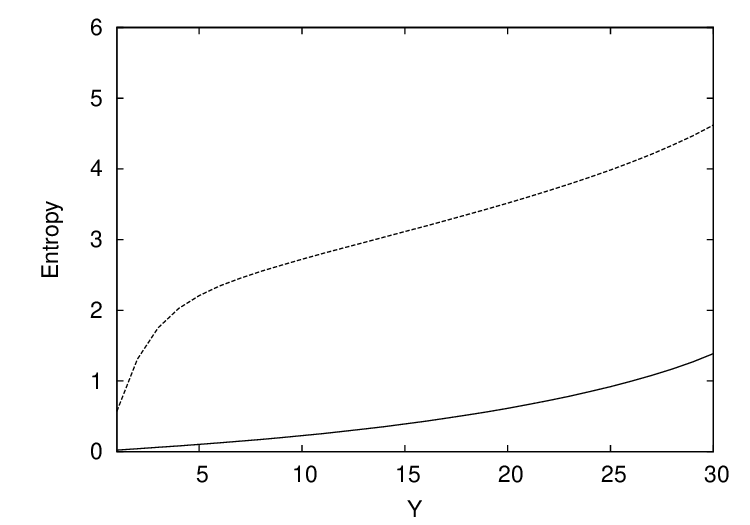, width=8 cm}
\epsfig{file=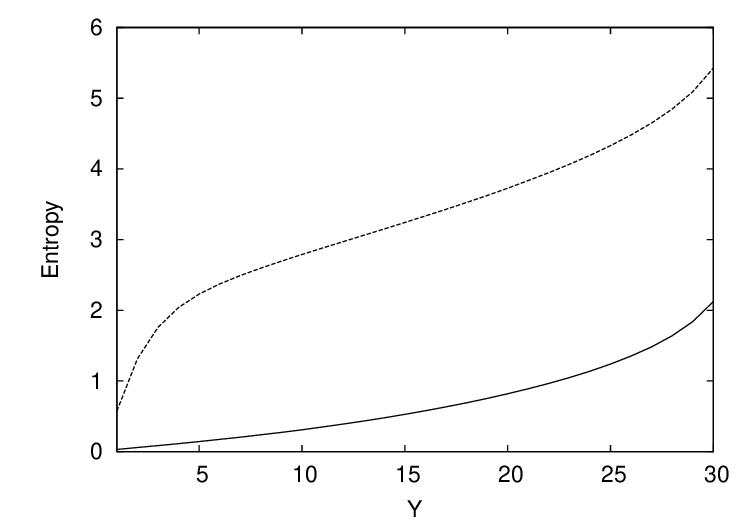, width=8 cm}
\epsfig{file=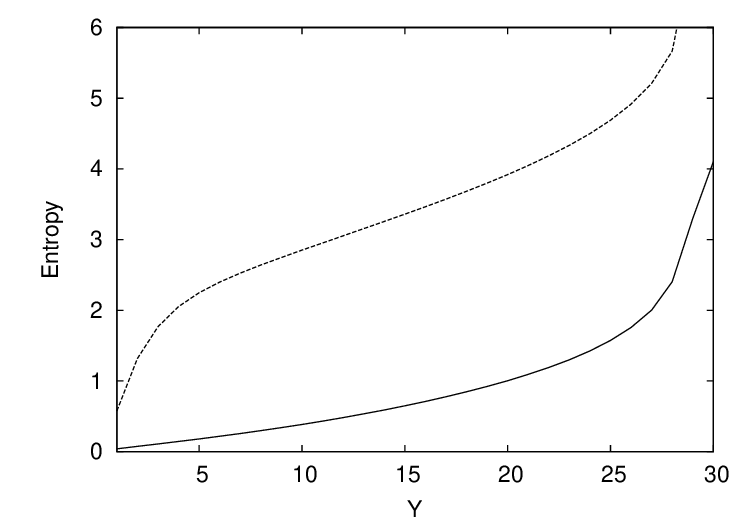, width=8 cm}
\caption{Production entropy $S_{prod}(Y)$
(upper curves) vs
cut pomeron entropy $S(Y)$ (lower curves)
for $\lambda=0.001, 0.002$, (upper panels, left and right respectively)
and $\lambda=0.003,0.004$ (lower panels, left and right
respectively)}
\end{center}
\label{fig12}
\end{figure}
However in the bulk of the interval $S^{prod}(Y)$ grows with $Y$ significantly slower.
Between $7<Y<30$ it grows roughly as $Y^p$ with
$p=0.3,0.4,0.45$ and 0.54 for $\lambda=0.001,0.002,0.003$ and
0.004 respectively.

\section{Conclusions}
We considered RGM without loops, so that in the quasi-classical
approximation,  with $\alpha'=0$ in the pomeron Regge trajectory.
Using the technique developed in ~\cite{cm1,cm2} we split the
contribution from
cut and uncut pomerons according to AGK rules and constructed
generating function for cross-sections $\sigma^{(n)}$
from $n$  cut pomeron exchanges. The latter, if normalized, may
give
cut pomeron probabilities $P_n$.

We considred separately the fan  configuration with only splitting
 of pomerons and the general one with also of their fusion.
The results are fundamentally different in these two cases.

For the fan configuration all $\sigma^{(n)}$ are found to be positive.
So  probabilities $P_n$ can be directly proportional to
$\sigma^{(n)}$. However the sum of $\sigma^{(n)}$ is finite only in a
restricted domain of rapidity $Y$ and coupling constant $\lambda$
outside of which the sum diverges, since $\sigma^{(n)}$ grows with $n$
staying positive. So  probabilistic interpretation is only
possible in this domain, where $P_n$ behaves as
$C\exp(-\Delta(Y,\lambda) n$.

In the general case however cross-cections $\sigma^{(n)}$ turn out to
change sign with $n$ and so cannot be directly related to
probabilities. We propose to define probabilities from the modulus
$|\sigma^{(n)}|$, since it in any case gives the weight of
the $n$ cut pomeron exchange cross-section. The resulting $P_n$
are found to be quite smooth and so appropriate for this
identification,
Similar to the fan configuration they  can  be normalized only in a
certain restricted domain of $Y$ and $\lambda$, in fact much smaller
domain than for fans. Still the behavior of $P_n$ inside the
allowed domain turns out to be tne same $P_n=C\exp(-\Delta(Y,\lambda) n$

We found numerically probabilities and entropy in these two cases
and convoluting them with the Poisson distribution for production
of particles from the single pomeron found the experimentally
relevant production probabilities and entropy. In the bulk of allowed
values of rapidity the latter grows
with $Y$ approximately as $\ln Y$, much slower than in popular
one dimensional models.

\section{Appendix 1. Fan equation}
Consider the typical fan equation
\[\dot{\psi}=\mu\psi-\lambda\psi^2\]
with the initial condition
$\psi(0)=g$.
To solve we present
\[\psi(y)=e^{\mu y}\phi(y).\]
Then we get the equation for $\phi$
\[\dot{\phi}=-\lambda e^{\mu y}\phi^2,\ \ {\rm or}\ \
\pd_y\psi^{-1}=\lambda e^{\mu y}\]
with the solution
\[\psi^{-1}=\frac{\lambda}{\mu}e^{\mu y}+C.\]
To find $C$ we use the  initial condition
\[\psi^{-1}(0)=\frac{1}{g}=\frac{\lambda}{\mu}+C,\ \
{\rm so\ that}\ \ C=\frac{1}{g}-\frac{\lambda}{\mu}.\]
Thus we find $\phi$
\beq
\phi^{-1}=\frac{1}{g}+\frac{\lambda}{\mu}\Big(e^{\mu y}-1\Big)
\ \ {\rm and}\ \
\psi=\frac{ge^{\mu y}}{1+\frac{g\lambda}{\mu}\Big(e^{\mu y}-1\Big)}.
\label{solfan}\eeq

\section{Appendix 2. Subtraction terms}
The subtraction term is
\[A^{(S)}=\sum_{i=1}^4A_i\]
where if generally
\[A=A(g_+,g_-,g_c|f_+,f_-,f_c)\]
then
\[A_1=A(g_+,0,0|f_+,f_-,f_c),\ \ A_2=A(0,g_-,0|f_+,f_-,f_c),\]\[
A_3=A(g_+,g_-,g_c|f_+,0,0),\ \ A_2=A(g_+,g_-,g_c|0,f_-,0).\]
Clearly all four terms have a similar structure. We start with $A_1$

Consider equations of motion for $\psi_i$ for $J_-=J_c=0$.
\[\dot{\psi}_+=\mu\psi_+
+\lambda(\psi_+^2+2\psid_+\psi_+)
-2\lambda\psid_c\psi_c+\sqrt{2}\lambda \psid_-\psi_c+J_+,\]
\[\dot{\psi}_-=\mu\psi_-
+\lambda(\psi_-^2+2\psid_-\psi_-)
-2\lambda\psid_c\psi_c+\sqrt{2}\lambda \psid_+\psi_c,\]
\[\dot{\psi}_c=\mu\psi_c
+\zeta\Big[-\sqq \lambda({\psi_c}^2+2\psid_c\psi_c)
+2\lambda\psi_c(\psid_++\psi_++\psid_-+\psi_-)-
\sqq\lambda\psi_+\psi_-\Big],\]
Two last equations are satisfied with $\psi_-=\psi_c=0$.
The first equation becomes
\beq\dot{\psi}_+=\mu\psi_+
+\lambda(\psi_+^2+2\psid_+\psi_+)+J_+.\label{eq1}.\eeq
In the equations for conjugate fields we have to put  $\psi_-=\psi_c=0$.
\beq\dot{\psid}_+=-\mu\psid_+
-\lambda({\psid_+}^2+2\psid_+\psi_+)
-J_+^\dagger,\label{eq2}\eeq
\beq\dot{\psid}_-=-\mu\psid_-
-\lambda{\psid_-}^2
-\sqq\lambda\psid_c\psi_+-J_-^\dagger,\label{eq3}\eeq
\beq\dot{\psid}_c=-\mu\psid_c+\zeta\Big[
\sqq \lambda{\psid_c}^2
-2\lambda\psid_c(\psid_++\psi_++\psid_-)+\sqq\lambda\psid_+\psid_-
+J_c^\dagger\Big].\label{eq4}\eeq

The corresponding action will be given by
\beq A_1=f\psi_+(Y)+\lambda
\int_0^Ydy {\psid_+}^2\psi_+.\label{actc1}\eeq
As we see the action depends on only two fields $\psi_+$ and
$\psid_+$. So only Eqs. (\ref{eq1}) and (\ref{eq2}) are to be
solved, the rest two being irrelevant for the action.
However both (\ref{eq1}) and (\ref{eq2}) do not depend on $\zeta$,
so that $\psi_+$ and $\psid_+$ do not depend on $\zeta$ either,
So the subtraction term $A_1$ does not depend on $\zeta$, will not
influence the probabilities $P_n$ and can be discarded,

Now consider $A_2$ with $J_+=J_c=0$. Then $\psi_+=\psi_c=0$. The obtained
equation for $\psi_-$ is the same (\ref{eq1}) with $J_+\to J_-$.
Its solution $\psi_-$ can generally be different from $\psi_+$ but
since in fact $J_-=J_+$ we get $\psi_-$ equal to $\psi_+$ in the
previous case.
The conjugate equations (\ref{eq2}) and (\ref{eq3}) become interchanged
with $\psid_+\leftrightarrow\psid_-$.. So the solution will be
$\psid_-$ equal to $\psid_+$ for $A_1$.
The action $A_2$ will be given by (\ref{actc1}) with $"+"$ fields
changed to $"-"$ fields. However we have just seen that they are
identical. So in the end we get $A_2=A_1$ and can also be discarded,

With that we pass to $A_3$ and $A_4$. Take $A_3$ when
$J^\dagger_-=J^\dagger_c=0$.

The three conjugate equations are
\[\dot{\psid}_+=-\mu\psid_+
-\lambda({\psid_+}^2+2\psid_+\psi_+)
+2\lambda\psid_c\psi_c-\sqq\lambda\psid_c\psi_--J_+^\dagger,\]
\[\dot{\psid}_-=-\mu\psid_-
-\lambda({\psid_-}^2+2\psid_=\psi_-)
+2\lambda\psid_c\psi_c-\sqq\lambda\psid_c\psi_+,\]
\[\dot{\psid}_c=-\mu\psid_c+\zeta\Big[
\sqq \lambda({\psid_c}^2+2\psid_c\psi_c)
-2\lambda\psid_c(\psid_++\psi_++\psid_-+\psi_-)+\sqq\lambda\psid_+\psid_-
\Big].\]
They are satisfied with $\psid_-=\psid_c=0$. The first equation becomes
\beq
\dot{\psid}_+=-\mu\psid_+
-\lambda({\psid_+}^2+2\psid_+\psi_+)-J_+^\dagger\label{eq5}\eeq
with the non-trivial solution $\psid_+$.
The equations for the fields themselves become
\beq \dot{\psi}_+=\mu\psi_+
+\lambda(\psi_+^2+2\psid_+\psi_+)+J_\pm,\label{eq6}\eeq
\beq\dot{\psi}_-=\mu\psi_-
+\lambda\psi_-^2
+\sqrt{2}\lambda \psid_+\psi_c+J_\pm,\label{eq7}\eeq
\beq\dot{\psi}_c=\mu\psi_c
+\zeta\Big[-\sqq \lambda{\psi_c}^2
+2\lambda\psi_c(\psid_++\psi_++\psi_-)-\sqq\lambda\psi_+\psi_-
-J_c\Big]\label{eq8}\eeq
and the action can be taken in the conjugate form
\beq A_3=g\psid_+(0)+
\lambda\int_0^Ydy   \psid_+\psi_+^2.\label{actc3}\eeq
Fields $\psid_+$ and $\psi_+$ are solutions of the coupled equations
(\ref{eq5}) and (\ref{eq6}) and are $\zeta$-independent,
So  part  $A_3$  does not depend on $\zeta$ and
can be discarded in search of probabilities.
Due to symmetry between "+" and "-" fields the same can be expected
for $A_4=A_3$.

The net result of this derivation is that subtractions only change
the part of action independent of $\zeta$ and need not be accounted
for when calculating the probabilities.\\
\\
{\bf Declarations}\\

\noindent * Funding --None.

\noindent * Availability of data and material --Not applicable.

\noindent * Competing interests -- Not applicable.

\edo